\documentclass[preprint,review,12pt]{amsart}

\usepackage{amsmath}
\usepackage{subfigure}
\usepackage{amssymb}
\usepackage{graphicx}

\newtheorem{theorem}{Theorem}[section]

\theoremstyle{definition}

\newtheorem{exmp}[theorem]{Example}
\newtheorem{rem}[theorem]{Remark}
\newtheorem{counterexmp}[theorem]{Counter Example}

\numberwithin{equation}{section}

\title[Alpha Power Transformed X-Lindley Distribution]{Bayesian Estimation and Stochastic Comparison of the Alpha Power Transformed X-Lindley Distribution with Application}

\author[R. Moharana]{Rajesh Moharana}

\address[R. Moharana]{Department of Mathematics, School of Advanced Sciences, Vellore Institute of Technology, Vellore - 632014, Tamil Nadu, India}
\email{{\tt rajeshmoharana31@gmail.com}}

\author[K. Maiti]{Kousik Maiti}

\address[K. Maiti]{School of Applied Science $\&$ Humanities, Haldia Institute of Technology, Haldia - 721657, West Bengal, India}
\email{{\tt Corresponding author: kousikulu@gmail.com}}

\author[Saileshwari M.]{Saileshwari M}
\address[Saileshwari M.]{Department of Mathematics, Indian Institute of Technology Bhilai, Raipur-492015,India}
\email{\tt asrifa$@$iitbhilai.ac.in}



\date{\today}

\begin{document}

\begin{abstract}
This paper presents new statistical insights into the Alpha Power Transformed X-Lindley distribution by focusing on two under explored dimensions: stochastic ordering and Bayesian estimation. While the Alpha Power Transformed X-Lindley distribution model has been recently introduced and applied using various classical estimation techniques, our study advances its theoretical and practical scope. We derive conditions for different stochastic orders such as likelihood ratio, hazard rate, mean residual life and usual stochastic order backed by rigorous proofs and visual illustrations. Additionally, a Bayesian framework is developed for parameter estimation using informative and non-informative priors, and posterior analysis is performed via MCMC techniques. The effectiveness of these methods is demonstrated through a comprehensive simulation study and applied to real-world data sets from reliability and biomedical contexts. The results affirm the robustness and flexibility of the proposed distribution in modeling skewed lifetime data. Our findings position the Alpha Power Transformed X-Lindley distribution model as a versatile tool in applied statistics, with potential applications extending well beyond its original domain.
\end{abstract}

\maketitle

\section{Introduction}

Statistical modeling of lifetime data is a critical area of research in reliability engineering, survival analysis and biomedical studies. One of the key challenges in this field is to develop models that can accurately represent real-world phenomena, particularly when the data exhibit skewness, heavy tails or non-monotonic hazard rates. Classical models such as the exponential, gamma and Weibull distributions are often limited in their ability to capture such complex behavior, which has led to the development of more flexible alternatives. The X-Lindley distribution which combines features of both the exponential and Lindley distributions, has emerged as a promising model for lifetime data. It offers greater flexibility in modeling increasing and decreasing failure rates, making it suitable for a variety of practical situations. However, even this distribution has limitations when it comes to capturing skewness and tail behavior more precisely. To address these kind of limitations, the Alpha Power Transformation (APT) method was introduced by Mahdavi and Kundu \cite{mahdavi2017new}. This transformation enhances a baseline distribution by introducing a new shape parameter which allows control over the distributions skewness and kurtosis. The APT method has been used by numerous researchers to create novel statistical distributions. For example, by applying the APT approach to the inverse Lindley distribution, Dey et al. \cite{dey2019alpha} introduced the APT inverse Lindley distribution and demonstrated an upside-down bathtub hazard rate behavior of it. Similarly, the APT Lindley distribution was developed and its application to earthquake data examined by Dey et al. \cite{dey2019alpha1}. The APT Weibull distribution is a three-parameter model that Nassar et al. \cite{nassar2017alpha} proposed as an extension of the Weibull distribution. The APT extended exponential distribution which includes the APT exponential, APT Lindley, exponential, gamma and Lindley distributions as special instances, was introduced by Hassan et al. \cite{hassan2018alpha}. Eissa and Sonar \cite{eissa2023alpha} introduced the APT extended power Lindley distribution, while Nassar et al. \cite{nassar2019marshall} applied the APT approach to the Marshall-Olkin distribution. Further, Eltehiwy \cite{eltehiwy2020alpha} proposed the APT power inverse Lindley distribution, and Aldahlan \cite{aldahlan2020alpha} developed an APT-based Log-Logistic model. Other notable contributions include the APT power function distribution by Okorie et al. \cite{okorie2021alpha} and the APT Lomax distribution by Amer \cite{amer2020alpha}. These developments demonstrate the adaptability of the APT method in constructing more flexible statistical models.

Very recently, Alsadat \cite{alsadat2024new} have created the Alpha Power Transformed X-Lindley (APTXL) distribution by applying the APT method to the X-Lindley distribution.  A random variable $X$ is recognized to follow a two-parameter APTXL distribution, which is defined by a scale parameter $\beta$ and a shape parameter $\alpha$, if its probability density function ($pdf$) is defined as
\begin{eqnarray} \label{eqn3}
	f_{APTXL}(x|\alpha,\beta)=
	\frac{(2+\beta+x)\beta^2 \ln \alpha}{(\alpha-1) (1+\beta)^2} \exp{(-\beta x)} \alpha^{\biggl[1-\biggl(1+\frac{\beta x}{(1+\beta)^2}\biggr) \exp{(-\beta x)}\biggr]}\nonumber\\
\end{eqnarray}
where $x>0$ and $\alpha(\neq 1),~\beta>0$. It is important to note that, when the parameter $\alpha \to 1$, 
the APTXL distribution reduces to its baseline X--Lindley distribution (see Chouia and Zeghdoudi \cite{chouia2021xlindley}). The corresponding cumulative distribution function ($cdf$) of the $APTXL$ distribution is given by
\begin{eqnarray} \label{eqn4}
	F_{APTXL}(x|\alpha,\beta)=
	\frac{\alpha^{\biggl[1-\biggl(1+\frac{\beta x}{(1+\beta)^2}\biggr)\exp{(-\beta x)}\biggr]}-1}{\alpha-1}   &\hbox{;} ~x>0~, ~\alpha(\neq 1),~\beta>0.\nonumber\\
\end{eqnarray}
Henceforth, a random variable $X$ that is characterized by the distribution presented in Eqn. (\ref{eqn3}) will be represented as $X \sim APTXL(\alpha, \beta)$. This transformation results in a two-parameter model that provides improved flexibility and a better fit for complex data sets. Recent work has explored various properties of the APTXL distribution, including its moments, moment-generating function, quantile function and hazard rate behavior. Estimation of parameters using classical approaches such as maximum likelihood, Anderson Darling, Cramer vin misses, Ordinary least square and weighted least square has also been investigated. Furthermore, applications of the APTXL model to meteorological data sets, especially in modeling rainfall, have shown promising results in terms of goodness-of-fit compared to traditional models.

Despite these advances, certain important aspects of the APTXL distribution remain unexplored. One such area is stochastic ordering, which plays a vital role in comparing random variables in reliability and risk assessment. Stochastic ordering provides a systematic way to determine whether one random variable tends to take on larger values than another. This is particularly useful in fields such as medical treatment comparisons, risk management, and maintenance planning. However, no comprehensive study has yet been conducted on the stochastic ordering properties of the APTXL distribution. Another important limitation of existing research is the absence of a Bayesian estimation framework. While classical methods like maximum likelihood estimation are widely used, they may perform poorly in small samples or in the presence of parameter uncertainty. Bayesian methods offer an attractive alternative by incorporating prior knowledge into the analysis and providing complete posterior distributions for the parameters. These methods are particularly useful in fields where expert opinion or historical data is available. However, the Bayesian estimation of APTXL parameters has not yet been developed or studied in the literature. In addition to addressing these theoretical gaps, this study introduces the use of the APTXL distribution in new application areas beyond meteorology. We consider data sets from reliability and biomedical contexts, which present different distributional challenges and demonstrate the versatility of the proposed model. The performance of the APTXL distribution is evaluated using various graphical and numerical techniques, and its fit is compared with that of competing models. The main objectives of this paper are summarized as follows:
\begin{itemize}
	\item[$\bullet$] To provide a theoretical development of various stochastic orders for the APTXL distribution, including the likelihood ratio order, hazard rate order, mean residual life order, and usual stochastic order. These theoretical results are further supported by illustrative examples and counterexamples.
	
	\item[$\bullet$] To develop a Bayesian estimation framework for the parameters of the APTXL distribution using appropriate prior distributions and simulation-based methods. The Bayesian estimators are evaluated through a detailed simulation study and compared with their classical counterparts.
\end{itemize}
The remainder of this paper is structured as follows. Section 2 develops the stochastic ordering properties of the APTXL distribution, including results for likelihood ratio, hazard rate, mean residual life, and usual stochastic orders, supported by illustrative examples and counterexamples. Section 3 introduces the Bayesian estimation framework, while Section 4 derives Bayesian estimators under different loss functions such as the squared error, LINEX, and generalized entropy loss functions, along with the Markov Chain Monte Carlo (MCMC) algorithm used for computation. Section 5 presents a detailed simulation study to assess the performance of the proposed estimators in terms of bias and mean squared error. Section 6 demonstrates the practical applicability of the APTXL distribution using two real-world data sets from reliability and biomedical domains. Finally, Section 7 concludes the paper and outlines possible directions for future research.
\section{Stochastic Ordering}
\begin{figure}[h]
	\subfigure[]{\includegraphics[height=1.5in, width = 2.3in]{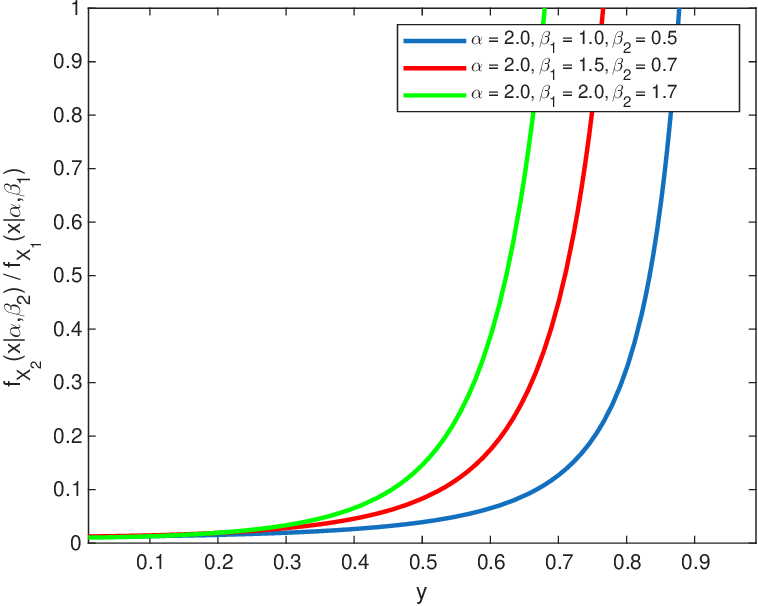} \label{ex}}
	\subfigure[]{\includegraphics[height=1.5in, width = 2.3in]{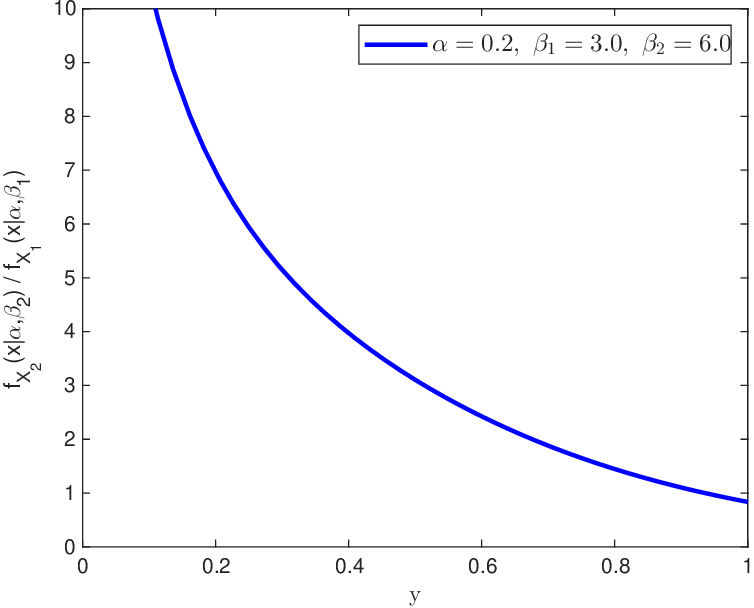} \label{co}}
	\caption{(a) Plot the function representing the ratio of the $pdfs$ of $ f_{X_1}(x|\alpha, \beta_1) $ and $ f_{X_2}(x|\alpha, \beta_2 )$ as mentioned in Example \ref{example}; and (b) represents the plot of the  ratio of the $pdfs$ of $ f_{X_1}(x|\alpha, \beta_1) $
		and $ f_{X_2}(x|\alpha, \beta_2) $ as given in Counterexample \ref{stocounter}}.
	\label{fig3}
\end{figure}

Stochastic ordering is esteemed as a critical approach in reliability and various other fields for the comparative evaluation of behaviors. In the context of two independent random variables, $X_1$ and $X_2$, characterized by their cumulative distribution functions (cdfs) $F_{X_1}(.)$ and $F_{X_2}(.)$, probability density functions (pdfs) $f_{X_1}(.)$ and $f_{X_2}(.)$, hazard rate functions $h_{X_1}(.)$ and $h_{X_2}(.)$, along with their survival functions $R_{X_1}(.)$ and $R_{X_2}(.)$, and mean residual life functions $mrl_{X_1}(.)$ and $mrl_{X_2}(.)$. It can be established that $X_1$ is deemed smaller than $X_2$ in the context of stochastic ordering.
\begin{enumerate}
	\item[$(i)$] A Stochastic order, denoted as $(X_1\leq_{st}X_2)$ is defined by the condition that $F_{X_1}(x)\leq F_{X_2}(x)$ for all $x$ in the positive real numbers $\mathbb{R^+}$.
	\item[$(ii)$] The Hazard rate order, represented as $(X_1\leq_{hr}X_2)$ occurs when the $h_{X_1}(x)\leq h_{X_2}(x)$ for all $x$ in $\mathbb{R^+}$.
	\item[$(iii)$] The likelihood ratio order, indicated as $(X_1\leq_{lr}X_2)$ is established when the ratio $\frac{f_{X_2}(x)}{f_{X_1}(x)}$ is an increasing function of \(x\) within the domain of positive real numbers.
	\item[$(iv)$] Lastly, the mean residual life order, denoted as $(X_1\leq_{mrl}X_2)$ is satisfied if $E(X_1-t|X_1<t)\leq E(X_2-t|X_2<t)$ for all \(t\) in \(\mathbb{R^+}\).
\end{enumerate}
In the following, we are providing the likelihood ratio ordering between the APTXL distributions under the specific conditions over the distribution's parameters. 
\begin{theorem}
	\label{thm1}
	Let us consider two independent random variables  $X_1$ and $X_2$. Assume that $X_1 \sim APTXL (\alpha_1,\beta_1)$ and $X_2 \sim APTXL (\alpha_2,\beta_2)$  where $\alpha_1 ~(\neq 1)>0, \alpha_2 ~(\neq 1)>0, \beta_1 >0$ and $\beta_2 >0$. If $\alpha_1=\alpha_2=\alpha$ and $\beta_1 \geq \beta_2$, then $X_1 \leq_{lr} X_2$.
\end{theorem}
Proof: From Eqn. (\ref{eqn3}), we have
\begin{eqnarray}\label{eqn13}
	\frac{f_{X_2}(x|\alpha_2, \beta_2)}{f_{X_1}(x|\alpha_1, \beta_1)} &=& \frac{(\alpha_2-1) (1+\beta_2)^2 \beta_2^2 (2+\beta_2+x) \exp{(-\beta_2 x)} \ln \alpha_2 }{{(\alpha_1-1) (1+\beta_1)^2 \beta_1^2 (2+\beta_1+x) \exp{(-\beta_1 x)}\ln \alpha_1}}\nonumber\\&~&\times\frac{\alpha_2^{\biggl[1-\biggl(1+\frac{\beta_2 x}{(1+\beta_2)^2}\biggr) \exp{(-\beta_2 x)}\biggr]}}{\alpha_1^{\biggl[1-\biggl(1+\frac{\beta_1 x}{(1+\beta_1)^2}\biggr) \exp{(-\beta_1 x)}\biggr]}}.
\end{eqnarray}
Further, taking $\ln$ on both sides of the Eqn. (\ref{eqn13}), and then differentiating with respect to $x$ will give
\begin{eqnarray}
	\frac{d}{dx} \ln \biggr(\frac{f_{X_2}(x|\alpha_2, \beta_2)}{f_{X_1}(x|\alpha_1, \beta_1)}\biggl) &=& \frac{1}{2+\beta_2+x}-\frac{1}{2+\beta_1+x}+(\beta_1-\beta_2)x\nonumber\\ \nonumber
	&~&  + \beta_2 \biggr(1+\frac{\beta_2 x}{(1+\beta_2)^2}\biggl)\exp(-\beta_2 x) \ln \alpha_2\\&~&  - \beta_1 \biggr(1+\frac{\beta_1 x}{(1+\beta_1)^2}\biggl)\exp(-\beta_1 x)\ln \alpha_1\nonumber\\
	&~&-  \frac{\beta_2 \exp(-\beta_2 x)\ln \alpha_2}{(1+\beta_2)^2} + \frac{\beta_1 \exp(-\beta_1 x)\ln \alpha_1}{(1+\beta_1)^2}.
\end{eqnarray}
Thus, $\frac{d}{dx} \ln \bigg(\frac{f_{X_2}(x|\alpha_2, \beta_2)}{f_{X_1}(x|\alpha_1, \beta_1)}\bigg)\geq 0$ for $\alpha_1=\alpha_2=\alpha$ and $\beta_1 \geq \beta_2$. It suggests that $X_1$ is stochastically smaller than $X_2$ with respect to likelihood ratio order.
To demonstrate the validity of Theorem \ref{thm1}, we present both a representative example and a counterexample. Prior to this, it is necessary to address a graphical limitation arising from the fact that the cumulative distribution function is defined over the domain $x \in \mathbb{R}^+$. This unbounded domain poses difficulties for direct visualization. A standard remedy is to introduce a transformation that maps $x$ onto a new variable $y$ confined to the finite interval $(0,1)$. In particular, we adopt the mapping
$x = \ln \big(\frac{1}{1-y}\big)$ for $y \in (0,1)$. This transformation converts the infinite domain $\mathbb{R}^+$ into a bounded interval, thereby facilitating clearer graphical representation while preserving the essential properties of the original function. Under this framework, we first provide an example verifying Theorem \ref{thm1}, followed by a counterexample that underscores the necessity of the theorem's assumptions for ensuring its validity. 
\begin{exmp}\label{example}
	Let $X_1$ and $X_2$ represent two sets of independent random variables, where $X_1 \sim APTXL(\alpha_1,\beta_1)$ and $ X_2 \sim APTXL (\alpha_2,\beta_2)$. The parameters are defined as $\beta_1$ = (1.0, 1.5, 2.0), $\beta_2$ = (0.5, 0.7, 1.7), and \(\alpha_1 = \alpha_2 = \alpha = 2\). It is evident that the conditions outlined in Theorem \ref{thm1} are satisfied. The ratio of the probability density function $f_{X_1}(x|\alpha, \beta_1)$ and $f_{X_2}(x|\alpha, \beta_2)$ is presented in Table \ref{t1} for different choices of $x$, and illustrated graphically in Figure \ref{t1}. The results indicate that the increasing ratio supports the conclusion that $X_1 \leq_{lr} X_2$, thereby affirming the likelihood ratio order as proposed in Theorem \ref{thm1}.
\end{exmp}
The counterexample presented below highlights that the result established in Theorem \ref{thm1} is not applicable when $ \beta_1 \ngeq \beta_2 $.
\begin{counterexmp}\label{stocounter}
	Let $\alpha$ = 0.2, $\beta_1$ = 3.0 and $\beta_2$ = 6.0. Clearly, all conditions outlined in Theorem \ref{thm1} are fulfilled, except for the condition that $ \beta_1 \geq \beta_2$. The relationship between $pdfs$ of APTXLs distribution, denoted as $f_{X_1}(x|\alpha, \beta_1)$ and $f_{X_2}(x|\alpha, \beta_2)$, is illustrated in Figure \ref{co}, derived from the numerical values of the parameters. And we can conclude that the non-increasing behavior of the ratio indicated that $X_1 \nleq_{lr} X_2 $. This provides a counterexample demonstrating that the likelihood ratio order does not hold.
\end{counterexmp}
\begin{table}[h]
	\centering
	\caption{Numerical values of the ratio $f_{X_2}(x|\alpha,\beta_2)/f_{X_1}(x|\alpha,\beta_1)$ 
		with respect to $x$ under different combinations of ($\beta_1$, $\beta_2$) and $\alpha=2$.}
	\label{t1}
	\begin{tabular}{|c|c|c|}
		\hline
		($\beta_1$,$\beta_2$) & $x$ & $f_{X_2}(x|\alpha,\beta_2)/f_{X_1}(x|\alpha,\beta_1)$   \\
		\hline
		(1.0,0.5)&0.1  & 0.4629  \\
		& 0.5 & 0.4783  \\
		& 2.5 & 0.7121  \\
		& 5.0 & 1.8636  \\
		\hline
		(1.5,0.7) & 0.1 & 0.3582  \\
		& 0.5 & 0.3835  \\
		& 2.5 & 0.9101  \\
		& 5.0 & 5.5105  \\
		\hline
		(2.0,1.7) & 0.1 & 0.7588  \\
		& 0.5 & 0.7864  \\
		& 2.5 & 1.2290  \\
		& 5.0 & 2.5925  \\
		\hline
	\end{tabular}
\end{table}
\begin{rem}
	The following implication is well known (Shaked and Shanthikumar \cite{shaked1994stochastic}):
	\begin{eqnarray*}
		X\leq_{lr}Y~ \Rightarrow &X\leq_{hr}Y& \Rightarrow ~ X\leq_{st}Y.
		\\ &\Downarrow& \\
		~&X\leq_{mrl}Y.&~ 
	\end{eqnarray*}
	Therefore, the hazard rate, the usual stochastic and the mean residual life ordering results followed by likelihood ratio order will hold under the setup given in Theorem $\ref{thm1}$.
\end{rem}
\section{Bayesian Estimation}

The Bayesian estimation framework facilitates the estimation of
parameters by merging prior beliefs with observed data. In this study, we obtain Bayesian estimates for the parameters of the APTXL distribution through the application of posterior distributions and Markov Chain Monte Carlo (MCMC) methods. The initial part of this section focuses on estimating the unknown parameters of the APTXL distribution by utilizing the well-known maximum likelihood estimation approach. 

Here, we consider a random sample of size $n$, denoted as $X_1,X_2,...,X_n$, which is sourced from the $pdf$ indicated in Eqn. (\ref{eqn3}). Therefore, the likelihood function for the APTXL distribution can be represented as follows.
\begin{eqnarray}\label{4.1}
	\mathcal{L}=\prod_i^nf_i(x;\alpha,\beta)
	&=&\biggl[\frac{\beta^2\ln \alpha}{(\alpha-1)(1+\beta)^2}\biggr]^n   \prod_i^n (2+\beta+x_i) \exp{\big(-\beta \sum x_i\big)} \nonumber \\&~&  \times\prod_i^n \alpha^{\biggl[1-\biggl(1+\frac{\beta x_i}{(1+\beta)^2}\biggr)\exp{(-\beta x_i)}\biggl]}.
\end{eqnarray}
Therefore, the log-likelihood function for the APTXL distribution is defined as follows

\begin{eqnarray}\label{eqn14}
	\ln \mathcal{L}&=&n\bigg[\ln(\ln \alpha)-\ln(\alpha-1)+2\ln\beta-2\ln(1+\beta)\bigg]+\sum_{i=1}^{n} \ln (2+\beta+x_i) \nonumber \\&~&- \beta \sum_{i=1}^{n} x_i  +\ln \alpha \sum_{i=1}^{n} \biggl[1-\biggl(1+\frac{\beta x_i}{(1+\beta)^2}\biggr)\exp{(-\beta x_i)}\biggl].
\end{eqnarray}

The Eqn. (\ref{eqn14}) must be partially differentiated with respect to $\alpha$ and $\beta$ in order to obtain the log-likelihood equations for the unknown parameters. The results must then be equated to zero. The resulting equations are as follows.

\begin{eqnarray}\label{eqn15}
	\frac{\partial \ln \mathcal{L}}{\partial \alpha}= n\biggl[\frac{1}{\alpha \ln \alpha} -\frac{1}{\alpha-1}\biggr]+\frac{1}{\alpha}\sum_{i=1}^{n}\biggl[1-\biggl(1+\frac{\beta x_i}{(1+\beta)^2}\biggr)exp(-\beta x_i)\biggr]=0\nonumber\\
\end{eqnarray}
and
\begin{eqnarray}\label{eqn16}\nonumber
	\frac{\partial \ln \mathcal{L}}{\partial \beta}&=& \biggl[\frac{2n}{\beta(1+\beta)}\biggr]+\sum_{i=1}^{m}\frac{1}{(2+\beta+x_i)}-\sum_{i=1}^{n} x_i+\ln \alpha \\&~&\times\sum_{i=1}^{n}\exp\{-\beta x_i\}
	\left[
	x_i+\frac{\beta x_i^2}{(1+\beta)^2}
	-\frac{x_i(1-\beta)}{(1+\beta)^3}
	\right]=0.
\end{eqnarray}
The $MLE$s of $\alpha$ and $\beta$ denoted by $\hat{\alpha}$ and $\hat{\beta}$ are obtained by solving the above nonlinear Eqns. (\ref{eqn15}) and (\ref{eqn16}).\\ 
{Although the primary focus of this study is on the Bayesian estimation of the parameters of the APTXL distribution, the $MLE$ method was also employed for comparison purposes. The log-likelihood function of the APTXL distribution is well-defined and finite for $\alpha > 0$ and $\beta > 0$, ensuring the existence of the $MLE$. Moreover, the log-likelihood surface was observed to be smooth and uni-modal, which confirms the uniqueness of the obtained estimates within the considered parameter space.}

As noted by Arnold and Press (\cite{arnold1983bayesian}), there is currently no established procedure for selecting suitable priors in Bayesian estimation. In this paper, we investigate the application of independent gamma priors for the parameters  $\alpha$ and $\beta$, which are anticipated to adhere to a gamma prior distribution characterized by parameters $(a_1, b_1)$ and $(a_2, b_2)$.

\begin{itemize}
	\item[(i)]  	$\alpha \sim Gamma(a_1, b_1)$, 
	$\pi(\alpha)= \frac{{b_1}^{a_1} \alpha^{a_1-1} \exp\{-b_1 \alpha\}}{\Gamma{(a_1)}}, ~\alpha > 0, a_1 > 0, b_1 > 0.$
	\item[(ii)]  $\beta \sim Gamma(a_2, b_2), 
	\pi(\beta)= \frac{{b_2}^{a_2} \beta^{a_2-1} \exp\{-b_2 \beta\}}{\Gamma{(a_2)}},  ~\beta>0, a_2 > 0, b_2 > 0.$			
\end{itemize}
Therefore, the prior density function associated with $\alpha$ and $\beta$ can be represented as
\begin{eqnarray} \label{5.1}
	\pi(\alpha) \propto  \alpha^{a_1-1} \exp\{-b_1 \alpha\} ~~\mbox{and}~~
	\pi(\beta)\propto  \beta^{a_2-1} \exp\{-b_2 \beta\}.
\end{eqnarray}	
The posterior distribution function, as defined by the Bayesian approach, is expressed as follows:
\begin{eqnarray}\label{5.2}
	\pi^{*}(\alpha,\beta|X) \propto \mathcal{L} \pi(\alpha) \pi(\beta).
\end{eqnarray}
By substituting the results from Eqns. (\ref{4.1}) and (\ref{5.1}) into Eqn. (\ref{5.2}), we obtain the following expression.
\begin{eqnarray}\nonumber
	\pi^{*}(\alpha,\beta|X) &\propto& \frac{\beta^{2n-a_2-1} n\ln\alpha }{(\alpha-1)^n(1+\beta)^{2n}} \exp\{-b_1 \alpha-\beta(b_2+\sum_{i=1}^{n}x_i)\} \prod_{i=1}^{n}(2+\beta+x_i)\\&~&\times\alpha^{\bigg[\sum_{i=1}^{n}\bigg(1-\bigg(1+\frac{\beta x_i}{(1+\beta)^2}\bigg)exp(-\beta x_i)\bigg)+\alpha_1-1\bigg]}.
\end{eqnarray}
Since this integral is typically intractable, numerical methods such as Markov Chain Monte Carlo (MCMC) method, introduced by Brooks and Stephen \cite{brooks1998markov} are used to approximate the posterior estimates. \\


\section{Bayesian Estimators under Loss Functions}
Numerous loss functions have been introduced to elucidate different loss structures. In this context, we examine three specific loss functions: one that is symmetric (SELF), and two that are asymmetric (LINEX and GELF) (see Maiti and Kayal \cite{maiti2021estimation}).

\subsection{Squared Error Loss Function (SELF)}	
The choice of loss function is a critical factor in Bayesian estimation. In this work, we derive Bayes estimates for both symmetric and asymmetric loss functions. A widely recognized symmetric loss function in the population is the squared error loss function (SELF). If $\eta$ is an estimator for the unknown parameter $\theta$, then the SELF is given by
\begin{eqnarray} \label{eqn 6.1}
	L(\theta, \eta)= (\eta-\theta)^2.
\end{eqnarray}
Regarding the SELF outlined in Eqn. (\ref{eqn 6.1}), the Bayes estimates for $\theta$ is  represented as follows

\begin{eqnarray} \label{eqn 6.2}
	{\hat{\theta}}_{SELF}= E_\theta(\theta|x).
\end{eqnarray}
The Bayes estimates for the parameters $\alpha$ and  $\beta$ with respect to the loss function indicated in Eqn. (\ref{eqn 6.1}) are presented as follows.


\begin{eqnarray} \label{eqn 6.3}
	\hat{\alpha}_{SELF}&=& \int_{0}^{\infty} \int_{0}^{\infty} \frac{ \beta^{2n-a_2-1} n\ln\alpha }{(\alpha-1)^n(1+\beta)^{2n}} \exp\{-b_1 \alpha-\beta(b_2+\sum_{i=1}^{n}x_i)\} \nonumber\\&~& \times \prod_{i=1}^{n}(2+\beta+x_i)  \alpha^{\bigg[\sum_{i=1}^{n}\bigg(1-\bigg(1+\frac{\beta x_i}{(1+\beta)^2}\bigg)exp(-\beta x_i)\bigg)+\alpha_1\bigg]} d\alpha d\beta
\end{eqnarray}
and
\begin{eqnarray} \label{eqn 6.4}
	\hat{\beta}_{SELF}&=&  \int_{0}^{\infty} \int_{0}^{\infty} \frac{ \beta^{2n-a_2} n\ln\alpha }{(\alpha-1)^n(1+\beta)^{2n}} \exp\{-b_1 \alpha-\beta(b_2+\sum_{i=1}^{n}x_i)\}\nonumber\\&~& \times \prod_{i=1}^{n}(2+\beta+x_i)\alpha^{\bigg[\sum_{i=1}^{n}\bigg(1-\bigg(1+\frac{\beta x_i}{(1+\beta)^2}\bigg)exp(-\beta x_i)\bigg)+\alpha_1-1\bigg]} d\alpha d\beta. 
\end{eqnarray}
\subsection{LINEX Loss Function (LLF)}
The square error loss function equates the impact of underestimations and overestimation's, which renders it ineffective in practical applications. For instance, the disaster involving the space shuttle highlighted the dangers of overestimating the reliability or average lifespan of solid fuel rocket boosters (see Feynman \cite{feynman1987mr}). When estimating reliability and hazard functions, it is evident that overestimation carries more severe implications than underestimation. As a result, an asymmetric loss function is recommended. In response to the limitations associated with the SELF, Varian \cite{varian1975bayesian}  proposed the LLF, which is defined as follows.
\begin{eqnarray} \label{eqn 6.5}
	L(\theta, \mu)= exp(c(\mu-\theta))- c(\mu-\theta)-1, && c\neq 0.
\end{eqnarray}
The degree of symmetry is determined by the size of $c$, while the direction of symmetry is indicated by the sign associated with $c$.
The LLF is suitable for scenarios in which the consequences of overestimation are more detrimental than those of underestimation. It has garnered significant attention, particularly in the context of estimating location parameters.
Concerning the LLF as presented in Eqn. (\ref{eqn 6.5}), the Bayes estimates of $\theta$ can be expressed as follows
\begin{eqnarray}
	\hat{\theta}_{LINEX} = -\bigg(\frac{1}{c}\bigg)\ln \bigg( E_\theta\big(exp(-c\theta|x)\big)\bigg), && c\neq0.
\end{eqnarray}
The Bayes estimates for the parameters  $\alpha$ and $\beta$ corresponding to the loss function specified in Eqn. (\ref{eqn 6.5}) are presented as follows

\begin{eqnarray} \label{eqn 6.7}
	\hat{\alpha}_{LINEX}&=&  -\bigg(\frac{1}{c}\bigg)\ln \bigg[\int_{0}^{\infty} \int_{0}^{\infty} \frac{ \beta^{2n-a_2-1} n\ln\alpha }{(\alpha-1)^n(1+\beta)^{2n}} \exp\{-(b_1+c)\alpha-\beta(b_2+\sum_{i=1}^{n}x_i)\}\nonumber\\&~& \times \prod_{i=1}^{n}(2+\beta+x_i)  \alpha^{\bigg[\sum_{i=1}^{n}\bigg(1-\bigg(1+\frac{\beta x_i}{(1+\beta)^2}\bigg)exp(-\beta x_i)\bigg)+\alpha_1-1\bigg]} d\alpha d\beta \bigg]\nonumber\\
\end{eqnarray}
and
\begin{eqnarray} \label{eqn 6.8}
	\hat{\beta}_{LINEX}&=&  -\bigg(\frac{1}{c}\bigg)\ln \bigg[ \int_{0}^{\infty} \int_{0}^{\infty} \frac{ \beta^{2n-a_2} n\ln\alpha }{(\alpha-1)^n(1+\beta)^{2n}} \exp\{-b_1\alpha-\beta(b_2+c+\sum_{i=1}^{n}x_i)\}\nonumber\\&~& \times \prod_{i=1}^{n}(2+\beta+x_i)\alpha^{\bigg[\sum_{i=1}^{n}\bigg(1-\bigg(1+\frac{\beta x_i}{(1+\beta)^2}\bigg)exp(-\beta x_i)\bigg)+\alpha_1-1\bigg]} d\alpha d\beta \bigg].\nonumber\\
\end{eqnarray}

\subsection{ Generalized Entropy Loss Function (GELF)}

Basu and Ebrahimi \cite{basu1991bayesian} along with Parsian et al. \cite{parsian1992minimaxity} noted that the LLF is inadequate for estimating the scale parameter. To address this issue, Basu and Ebrahimi \cite{basu1991bayesian} suggested a revised version of the LLF. Subsequently, Calabria and Pulcini \cite{calabria1994bayes} presented a different approach to the modified LLF, referred to as the generalized entropy loss function (GELF). This function is defined as follows:
\begin{eqnarray}\label{eqn 6.9}
	L(\theta, \mu)= \bigg(\frac{\mu}{\theta}\bigg)^p- p\ln (\mu-\theta)-1, && p\neq 0.
\end{eqnarray}
The variable $p$ indicates both the magnitude and the level of symmetry. When $p$ is greater than zero, the consequences of overestimating are more severe than those of underestimating. Conversely, when $p$ is less than zero, the implications of underestimating are more critical than those of overestimating. This loss function proves to be particularly relevant in scenarios involving water level estimation, where failing to accurately predict the peak water level is significantly more detrimental than overestimating it. In relation to the GELF as presented in Eqn. (\ref{eqn 6.9}), the Bayes estimates of $\theta$ can be expressed as follows
\begin{eqnarray} \label{eqn 6.10}
	\hat{\theta}_{GELF} =	 [E_\theta(\theta^{-p}|x)]^{-\frac{1}{p}}, p\neq 0.
\end{eqnarray}
It is worth mentioning that the Bayes estimate expressed in Eqn. (\ref{eqn 6.10}) abates to the Bayes estimate under the squared error loss function (SELF), entropy loss function (ELF), and precautionary loss function (PLF) when $p=-1,1 $ and $-2$ respectively. The PLF is especially relevant in cases where underestimating may lead to serious implications.
The Bayes estimates for the parameters $\alpha$ and $\beta$ associated with the loss function defined in Eqn.(\ref{eqn 6.9}) are presented as follows.

\begin{eqnarray} \label{eqn 6.11}
	\hat{\alpha}_{GELF}&=& \bigg[\int_{0}^{\infty} \int_{0}^{\infty} \frac{ \beta^{2n-a_2-1} n\ln\alpha }{(\alpha-1)^n(1+\beta)^{2n}} \exp\{-b_1\alpha-\beta(b_2+\sum_{i=1}^{n}x_i)\}\nonumber\\&~& \times \prod_{i=1}^{n}(2+\beta+x_i)  \alpha^{\bigg[\sum_{i=1}^{n}\bigg(1-\bigg(1+\frac{\beta x_i}{(1+\beta)^2}\bigg)exp(-\beta x_i)\bigg)+\alpha_1-p-1\bigg]} d\alpha d\beta\bigg]^{-\frac{1}{p}}\nonumber\\
\end{eqnarray}
and
\begin{eqnarray} \label{eqn 6.12}
	\hat{\beta}_{GELF}&=& \bigg[ \int_{0}^{\infty} \int_{0}^{\infty} \frac{ \beta^{2n-a_2-p-1} n\ln\alpha }{(\alpha-1)^n(1+\beta)^{2n}} \exp\{-b_1\alpha-\beta(b_2+\sum_{i=1}^{n}x_i)\} \nonumber\\&~& \times \prod_{i=1}^{n}(2+\beta+x_i)\alpha^{\bigg[\sum_{i=1}^{n}\bigg(1-\bigg(1+\frac{\beta x_i}{(1+\beta)^2}\bigg)exp(-\beta x_i)\bigg)+\alpha_1-1\bigg]} d\alpha d\beta\bigg]^{-\frac{1}{p}}.\nonumber\\
\end{eqnarray}
Note that the SELF Bayes estimates, as expressed in Eqns. (\ref{eqn 6.3}) and (\ref{eqn 6.4}), are derived by replacing $p=-1$ into the GELF Bayes estimates presented in Eqns. (\ref{eqn 6.11}) and (\ref{eqn 6.12}).
\subsection{MCMC algorithm for Bayesian Estimation}
To sample from the posterior distribution, we use the Metropolis-Hastings (M-H) algorithm, which is implemented in four steps (S-1 to S-4) as outlined below.
\begin{itemize}
	\item[S-1:] Initialize $\alpha^{(0)}$ and $\beta^{(0)}$.
	\item[S-2:] For each iteration t:
	\begin{itemize}
		\item[$(i)$] Sample a proposal $\alpha^{'}$ from a proposal distribution $q(\alpha^{'}|\alpha^{(t-1)})$ (e.g. a normal or gamma distribution)
		\item[$(ii)$] Compute the acceptance ratio:
		\begin{eqnarray*}
			r_\alpha= \frac{\pi(\alpha^{'}|X)}{\pi(\alpha^{t-1}|X)} \times \frac{q(\alpha^{t-1}|\alpha^{'})}{q(\alpha^{'}|\alpha^{(t-1)})}.
		\end{eqnarray*}
		
		\item[$(iii)$] Accept or reject: Let $u=U(0,1)$ is a random number,
		if $u<r_\alpha$, set $\alpha^{(t)}= \alpha^{'}$. Otherwise set $\alpha^{(t)}= \alpha^{t-1}$. 
		\item[$(iv)$] Repeat the same steps for $\beta$.

	\end{itemize}
	\item[S-3:] Repeat for a larger number of iterations (burn-in period + sampling phase)
	\item[S-4:] Estimate the posterior means
	\begin{eqnarray*}
		\hat{\alpha}=\frac{1}{T}\sum_{t=b}^{T} \alpha^{t} ~~\mbox{and}~~
		\hat{\beta}=\frac{1}{T}\sum_{t=b}^{T} \beta^{t},
	\end{eqnarray*}
	where $b$ is the burn-in period and $T$ is the total number of iterations.
\end{itemize}
\section{Simulation Study}
In this section, we carry out a detailed simulation study to observe the proposed estimates in terms of their average values, BIAS, and mean squared errors from two-parameter APTXL distribution. Here, we use three different types of complete sample $n=100, 150$ and $200$. All computational result are obtained on $R$ programming language. Parameter estimation was carried out using the \textit{optim()} function with the L-BFGS-B optimization method. The true value of $(\alpha, \beta)$ is taken as $(0.5, 1.5)$. The Bayesian estimates with respect to two symmetric loss functions  (squared error and generalized entropy) and asymmetric loss function as LINEX loss function are calculated. In LINEX and generalized loss function, we assume $c=-0.1, 0.001$ and $p=-0.5, 0.05$, respectively. In Table \ref{tob101}, we use the notation $\widehat{(.)}_{MLE}$, $\widehat{(.)}_{SQ}, \widehat{(.)}_{LINEX}$, and $\widehat{(.)}_{GE}$ are the maximum likelihood estimates, Bayes estimates under SELF, Bayes estimates under LLF, and Bayes estimates under GELE, respectively. The BIAS and mean squared errors of the estimates are obtained using the following formula
$\frac{1}{5,000}\sum_{i=1}^{5,000}(\hat{\chi}^i_k-\chi_k)^2$ and $ \frac{1}{5,000}\sum_{i=1}^{5,000}(\hat{\chi}^i_k-\chi_k)$, $k=1,2,3,4$, respectively. Here, $\chi_1=\alpha, \chi_2=\beta, \chi_3=R(t)$ and $\chi_4=h(t)$. All the Bayes estimates are calculated under the non-informative prior distributions with hyper-parameters are equal to zero. For the reliability and hazard rate functions, $t=0.75$ and $1.25$ are taken. The true values are $R(t)_{t=0.75}=0.304132, R(t)_{t=1.25}=0.148190$ and $h(t)_{t=0.75}=1.476369, h(t)_{t=1.25}=1.408362$. In Table \ref{tob101}, we have total eight columns. First, second and third columns are respectively for the sample size $(n)$, proposed estimates $(\alpha, \beta. R(t), h(t))$ and MLEs. Fourth to eight columns are for the Bayes estimates with respected to three loss functions. For each estimator has three rows. The MLEs, BIAS and MSE are calculated to the first to third rows, respectively. For the Bayes estimates, we use MCMC methods.

\begin{table}[h]
	\scriptsize
	\caption{Average values and MSEs of estimates for proposed estimates $\alpha=0.5, \beta=1.5$, reliability function $(R(t)_{t=0.75}=0.304132,~ R(t)_{t=1.25}=0.14819)$ and hazard function $(h(t)_{t=0.75}=1.476369,~h(t)_{t=1.25}=1.408362)$.}
	\begin{center}\label{tob101}
		\begin{tabular}{cccccccccccc}
			\hline
			&   && &$~~~~~~~~~~ \widehat{(.)}_{LINEX}$ &&&$~~~~~~~~~~~\widehat{(.)}_{GE}$&\\ \cline{5-6} \cline{8-9}
			$n$&  & $\widehat{(.)}_{MLE}$&$\widehat{(.)}_{SQ}$& $c=-0.1$ & $c=0.001$ &  &$p=-0.5$&$p=0.05$ \\
			\hline
			100 &$\alpha$  & 0.506285&0.504826&0.505086&0.504771&&0.504281&0.504081 \\
			&&0.006284&0.005236&0.004997&0.005228&&0.005210&0.005185\\
			&&0.001887&0.001056&0.001108&0.001047&&0.001034&0.001027\\
			&$\beta$ & 1.575548 &1.550860&1.570747&1.551402&&1.543280&1.541106 \\
			&& 0.075548&0.059428&0.063344&0.059888&&0.057264&0.055824\\
			&&0.313722 &0.286451&0.300528&0.286781&&0.264826&0.260771\\
			&$R(t)_{|0.75}$  &0.318721 &0.311462&0.319054&0.311082&&0.307512&0.303182 \\
			&& 0.014589&0.010106&0.011082&0.010788&&0.010290&0.010115\\
			&&0.017878 &0.013205&0.01188&0.013177&&0.010548&0.010418\\
			&$h(t)_{|0.75}$& 1.540498&1.516472&1.530530&1.516099&&1.512874&1.499082 \\
			&& 0.064129&0.052764&0.055008&0.052468&&0.052315&0.051185\\
			&&0.320011 &0.288421&0.305578&0.287661&&0.277850&0.255098\\
			&$R(t)_{|1.25}$ &0.171532 &0.154289&0.164775&0.154089&&0.157764&0.152607 \\
			&& 0.023342&0.017606&0.020461&0.017205&&0.012546&0.012080\\
			&&0.012095 &0.010852&0.011482&0.010802&&0.010467&0.010033\\
			&$h(t)_{|1.25}$& 1.479791 &1.440971&1.454465&1.440070&&1.431897&1.410405 \\
			&& 0.071430&0.041884&0.040205&0.041768&&0.038468&0.036186\\
			&&0.300302&0.277158&0.284058&0.276990&&0.264855&0.254465\\
			&&\\
			150 &$\alpha$ &0.504453&0.503764&0.502948&0.502774&&0.501624&0.501040 \\
			&&0.004453&0.003410&0.004082&0.003364&&0.002842&0.002705\\
			&& 0.001289&0.001053&0.001111&0.001048&&0.001017&0.001008\\
			&$\beta$ &1.554341&1.531621&1.537074&1.531204&&1.514025&1.512077 \\
			&&0.054341&0.045112 &0.037461&0.044689&&0.040725&0.040190\\
			&&0.194088&0.164282&0.172945&0.163825&&0.145278&0.142015\\
			&$R(t)_{|0.75}$ & 0.311995&0.310635&0.308646&0.310599&&0.308065&0.307976 \\
			&&0.007863&0.006482&0.007138&0.006456&&0.005104&0.005007\\
			&&0.011322&0.010708&0.011271&0.010699&&0.010142&0.010007\\
			&$h(t)_{|0.75}$&1.523160 &1.496085&1.512200&1.495724&&1.488266&1.483205 \\
			&&0.046791&0.041285&0.044992&0.041173&&0.041088&0.038435\\
			&&0.198023&0.176046&0.182002&0.175872&&0.174234&0.164208\\
			&$R(t)_{|1.25}$ & 0.161946&0.153687&0.157304&0.153571&&0.152847&0.152436 \\
			&& 0.013756&0.010092&0.011963&0.010279&&0.010033&0.010024\\
			&&0.007144&0.004893&0.006284&0.004772&&0.004193&0.004028\\
			&$h(t)_{|1.25}$&1.459832 &1.420873&1.433503&1.420009&&1.418255&1.414442 \\
			&&0.051471& 0.034658&0.380202&0.034552&&0.031325&0.030048\\
			&&0.184502&0.148392&0.149990&0.148172&&0.122043&0.110393\\	
			 			\hline
		\end{tabular}
	\end{center}
\end{table}

\begin{table}[h]
	\scriptsize
	\caption{Average values and MSEs of estimates for proposed estimates $\alpha=0.5, \beta=1.5$, reliability function $(R(t)_{t=0.75}=0.304132,~ R(t)_{t=1.25}=0.14819)$ and hazard function $(h(t)_{t=0.75}=1.476369,~h(t)_{t=1.25}=1.408362)$.}
	\begin{center}\label{tob1010}
		\begin{tabular}{cccccccccccc}
					\hline
 			200&$\alpha$ &0.502889&0.501684&0.501495&0.501443&&0.501283&0.501000 \\
			&&0.002889&0.001537&0.002286&0.001499&&0.001257&0.001192\\
			&&0.000916&0.000586&0.000724&0.000577&&0.000512&0.000486\\
			&$\beta$ &1.537014&1.517605&1.524205&1.516925&&1.504854&1.502899 \\
			&&0.037014&0.030527&0.033404&0.030519&&0.028884&0.026158\\
			&&0.150867&0.139425&0.145809&0.138706&&0.115822&0.111844\\
			&$R(t)_{|0.75}$ &0.311990&0.297504&0.302774&0.295809&&0.264779&0.250008 \\
			&&0.007858&0.006244&0.007058&0.006239&&0.005138&0.004783\\
			&&0.009303&0.007669&0.008157&0.007643&&0.006728&0.006002\\
			&$h(t)_{|0.75}$&1.507448&1.480698&1.490220&1.484064&&1.483122&1.480003 \\
			&&0.031079&0.026421&0.027778&0.026399&&0.025419&0.021601\\
			&&0.155156&0.120825&0.147552&0.120699&&0.105208&0.103131\\
			&$R(t)_{|1.25}$ &0.160553&0.152105&0.155428&0.152087&&0.151648&0.150526\\
			&&0.012363&0.008694&0.009582&0.008476&&0.007952&0.007626\\
			&&0.005900&0.003641&0.004507&0.003622&&0.002708&0.002177\\
			&$h(t)_{|1.25}$&1.443239&1.410850&1.420646&1.416077&&1.412536&1.411199 \\
			&&0.034877&0.027548&0.031991&0.027368&&0.024088&0.021116\\
			&&0.143518&0.116009&0.132225&0.115874&&0.108380&0.102551\\
			\hline
		\end{tabular}
	\end{center}
\end{table}

The following points can be observed from the tabulated values.
\begin{itemize}
	\item[$(a)$] We observe that the Bayes estimates for the three loss functions better the corresponding MLEs in terms of average values and MSEs.
	\item[$(b)$] Among the options taken into consideration, $c=0.001$ appears to be an excellent choice in terms of LLF.
	\item[$(c)$] We take GELF into account, the selection of $p=0.05$ appears to be reasonable.
	\item[$(d)$] It has been observed that the MSEs of the proposed estimates decrease with increasing sample size $n$.
	\item[$(e)$] As the sample size $n$ increases, the estimated MLE values get closer to the proposed estimated actual values.
\end{itemize} 


\section{Application to Real Data Sets}
In this part of the study, we analyze two real-world data sets to demonstrate the performance of the APTXL distribution.
\subsection{ Data Set-1: Survival time data}
The primary data set consists of survival time records (in days) for $72$ guinea pigs infected with virulent tubercle bacilli. These observations were conducted and reported by Bjerkedal \cite{bjerkedal1960acquisition}. Recently, it has been used by Mati and Kayal \cite{maiti2023estimating}. The details of the data set are presented in Table \ref{data1}.
\begin{table}[h]
	\centering
	\caption{Survival time data of guinea pigs.}
	\label{data1}
	\begin{tabular}{ccccccccccccccc}
		\hline
		0.10& 0.33& 0.44& 0.56& 0.59& 0.72& 0.74& 0.77& 0.92& 0.93 & 0.96& 1.00& 1.00\\1.02& 1.05&1.07& 1.07& 1.08& 1.08& 1.08& 1.09& 1.12& 1.13& 1.15& 1.16& 1.2\\ 1.21& 1.22& 1.22& 1.24 &1.3& 1.34& 1.36& 1.39& 1.44& 1.46& 1.53& 1.59& 1.6\\ 1.63& 1.63&1.68& 1.71& 1.72& 1.76& 1.83& 1.95& 1.96& 1.97& 2.02&2.13& 2.15\\ 2.16& 2.22& 2.3& 2.31&2.4 &2.45& 2.51& 2.53 & 2.54& 2.54& 2.78& 2.93& 3.27\\ 3.42& 3.47& 3.61& 4.02& 4.32& 4.58&5.55\\
		\hline
	\end{tabular}
\end{table}
\begin{table}[h]
	\scriptsize \centering  \caption{\label{table2} Descriptive Statistics for Survival time data of guinea pig. }
	\begin{center}
		\begin{tabular}{cccccccccc}
			\hline \\
			Sample size(n)&Mean &Standard Deviation&Minimum Value &	Maximum Value&Skewness&Kurtosis \\
			\hline \\
			72 &1.7682& 1.0355&0.10&5.55& 1.3419& 4.9911\\
			\hline
		\end{tabular}
	\end{center}
	
\end{table}

The APTXL distribution is compared with several well-known distributions, namely  the Exponential (E), Lindley (L), X-Lindley (XL) and Inverse X-Lindley (IXL) distributions. Their corresponding $pdfs$ are presented in Table~\ref{table13}.   
\begin{table}[h]
	\scriptsize \caption{\label{table13} Probability density functions of different distribution models used for comparison with the APTXL distribution.}
	\begin{center}
		\begin{tabular}{p{1cm} ccccccccc}
			\hline
			Models& Author(s)	& Pdf
			\\
			\hline
			APTXL & & refer  Eqn. (\ref{eqn3})
			\\
			IXL &  Beghriche et al. \cite{beghriche2023inverse} &
			$f(x;\theta)= \dfrac{\theta^2(2+\theta+x)\exp\{-\theta/x\}}{(1+\theta)^2 x^3},\quad x>0,\theta>0.$
			\\
			XL & Chouia and Zeghdoudi \cite{chouia2021xlindley} &
			$f(x;\beta)= \dfrac{\beta^2(2+\beta+x)\exp\{-\beta x\}}{(1+\beta)^2},\quad x>0,\beta>0.$
			\\
			L & Ghitany et al. \cite{ghitany2008lindley} &
			$f(x;\theta)=\dfrac{\theta^2}{\theta+1}(1+x)\exp\{-\theta x\},\quad x>0,\theta>0.$
			\\
			E& Balakrishnan \cite{balakrishnan1996exponential} &
			$f(x; \lambda)= \lambda \exp\{-\lambda x\},\quad x>0, \lambda >0.$
			\\
			\hline
			
		\end{tabular}
	\end{center}
\end{table}
For comparative evaluation, several statistical criteria are utilized, including the Kolmogorov-Smirnov (K-S) statistic, the negative log-likelihood ($-\ln \mathcal{L}$), the p-value associated with the K-S test, the Akaike Information Criterion ($AIC = 2k - 2 \ln \mathcal{L}$), the corrected Akaike Information Criterion ($AICc = AIC + \frac{2k(k+1)}{n - k - 1}$), the Bayesian Information Criterion ($BIC = k \ln(n) - 2 \ln \mathcal{L}$), and the Hannan-Quinn Information Criterion ($HQIC = 2k \ln(\ln(n)) - 2 \ln \mathcal{L}$).
In these expressions, $k$ denotes the number of parameters in the statistical model, $n$ represents the sample size, and $\mathcal{L}$ is the maximized value of the likelihood function. The most suitable distribution is identified as the one with the smallest values of $AIC, AICc, BIC, HQIC, -\ln \mathcal{L}, K-S$ and p-value is at its highest value.

\begin{table}[h]
	\scriptsize \caption{\label{table12}
	Goodness-of-fit statistics for the competing models based on data set-1}
\begin{center}
	\begin{tabular}{p{1cm} cccccccc}
		\hline
		
		Models&  MLEs& AIC& AICc& BIC& HQIC& {-$\ln \mathcal{L}$}
		&K-S & p-value\\
		\hline
		APTXL &  $ \hat{\alpha}$ = 260.0489 &190.9830&191.1569&195.5364&192.7957&93.4915
		&0.0894&0.6120 \\
		&$\hat{\beta}$ = 1.5099&&&&&&\\
		IXL&$\hat{\theta}$ = 0.9226 & 241.5690& 242.1324 &243.8460&241.8596&174.2842
		&0.1457& 0.0004\\
		XL &$\hat{\beta}$ = 0.7456    &223.1139&223.1712&225.3905&224.0202&110.5569
		&0.2694&5.8$e^{-05}$\\
		L &$\hat{\theta}$ = 0.8682 & 215.8569&217.1339&218.1336&216.7632&106.9285
		&0.2467&0.0003\\
		E&$\hat{\lambda}$ = 0.5655 & 228.0741&231.3058&230.3503&228.9804&113.0370
		&0.2945& 7.5$e^{-06}$ \\
		\hline
		
	\end{tabular}
\end{center}
\end{table}
Table~\ref{table12}, presents the goodness-of-fit statistics for several competing models. Among the distributions considered, the APTXL model provides the best fit to the data, exhibiting the lowest values of AIC $(190.9830)$, AICc $(191.1569)$, BIC $(195.5364)$, HQIC $(192.7957)$ and negative log-likelihood $(93.4915)$. Moreover, the K--S statistic $(0.0894)$ and its corresponding p-value $(0.6120)$ further confirm that the APTXL distribution provides an excellent fit to the data compared to the alternative models.

\begin{figure}[h]
\centering{%
	\begin{tabular}{cc}
		\subfigure[]{\label{histo1} \includegraphics[height=2.0in, width = 2.3in]{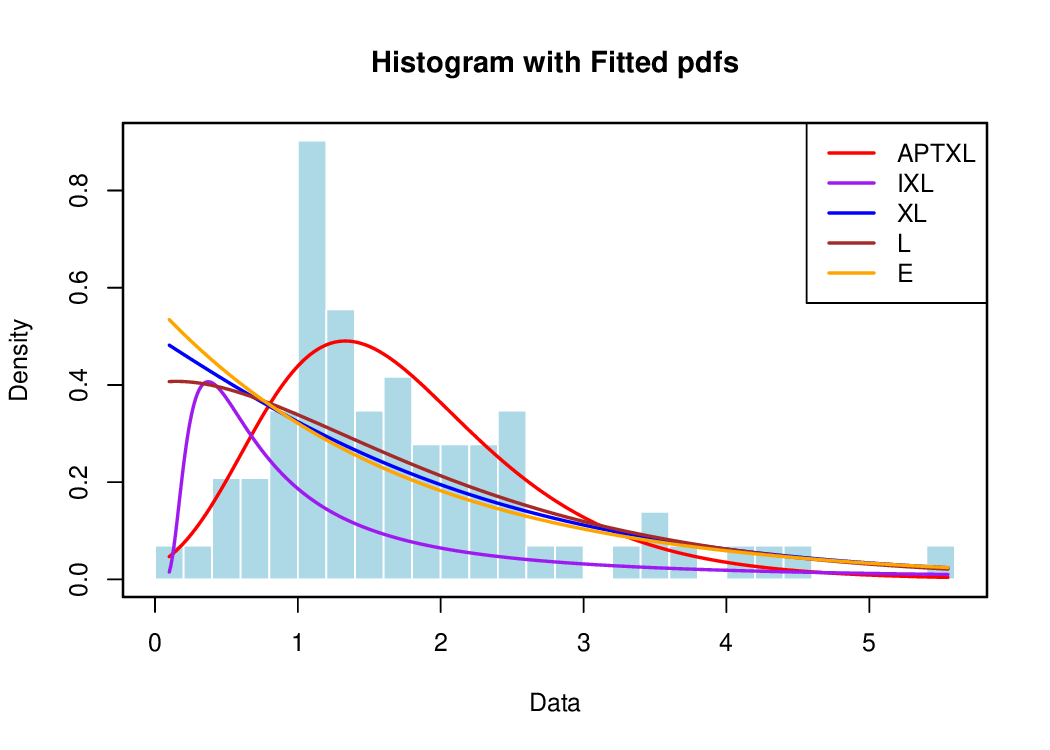}}
		\subfigure[]{\label{fittedcdf1} \includegraphics[height=2.0in, width = 2.3in]{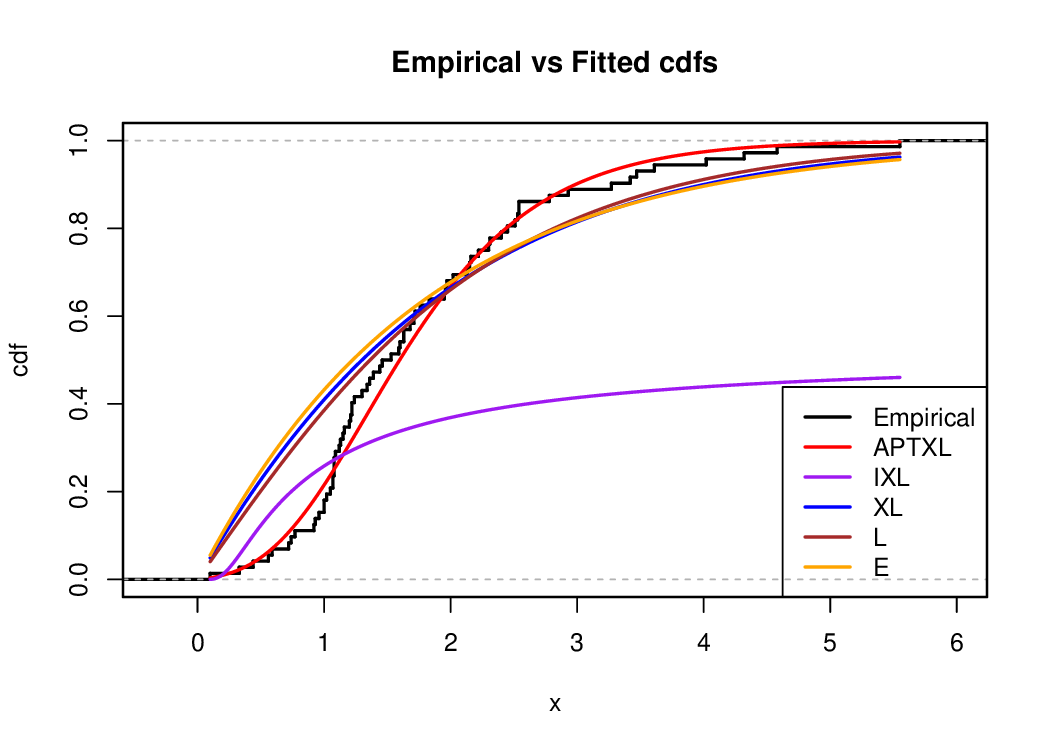}} \\
		\subfigure[]{\label{tt1} \includegraphics[height=2.5in, width = 2.3in]{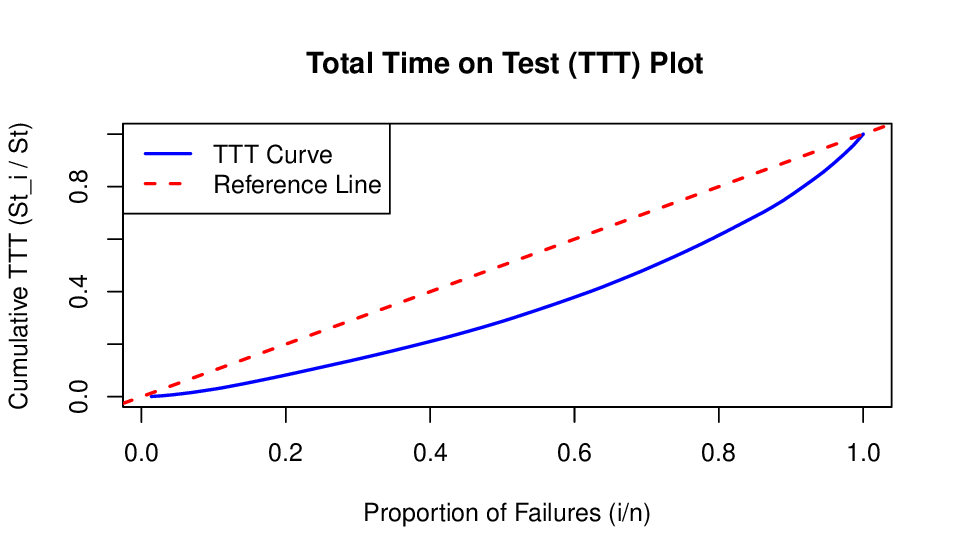}}
		\subfigure[]{\label{qq1} \includegraphics[height=2.5in, width = 2.3in]{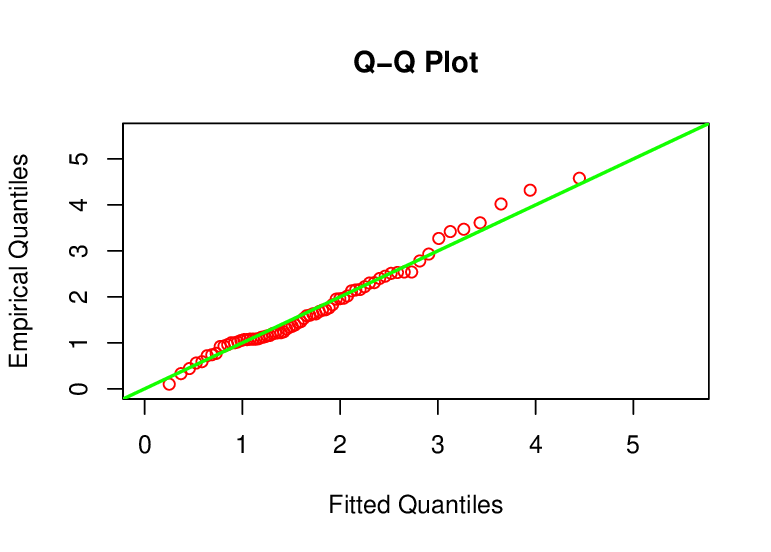}}
\end{tabular}}
\caption{$(a)$ The histogram and fitted $pdfs$ plot that showcases the APTXL distribution fitted to the survival time data, $(b)$ the empirical and fitted $cdfs$ plot associated with the Survival time data, $(c)$ the scaled TTT plot relevant to the survival time data and $(d)$ the Q-Q plot depicting the APTXL distribution of the survival time data.}
\end{figure}

The graphical analysis further supports the superiority of the APTXL distribution in modeling the given data set-1. The histogram with fitted $pdfs$ presented in Fig. \ref{histo1}, reveals that the APTXL curve closely follows the empirical distribution, effectively capturing both the peak and the overall shape of the observed data.
Similarly, in the empirical versus fitted $cdfs$ plot in Fig. \ref{fittedcdf1}, shows that the APTXL model aligns almost perfectly with the empirical cdf, indicating an excellent fit across the entire data range.	

Fig. \ref{tt1}, displays the scaled Total Time on Test (TTT) plot, which indicates that the hazard rate shape of the data set exhibits a particular trend, implying a non-constant failure rate. Furthermore, the Q-Q plot in Fig. \ref{qq1} reinforce the adequacy of the chosen distribution and demonstrate its effectiveness in modeling the data set. These visual assessments reinforce the statistical results, confirming that the APTXL distribution provides the most appropriate representation of the data set compared to the other competing models.

\subsection{ Data Set-2: Revolutions before the failure time data } 
The second empirical data set illustrates the count of millions of revolutions before failure for a sample of 23 ball bearings subjected to a life test. This data set is sourced from Lawless \cite{lawless2011statistical} and has been employed by Lee and Cho \cite{lee2017bayesian}. Recently, it has been deployed by Mati and Kayal \cite{maiti2021estimation}. The details of the data set are presented in Table \ref{data2}.
\begin{table}[h]
\centering
\caption{Revolutions before the failure time data.}
\label{data2}
\begin{tabular}{ccccccccccccccc}
	\hline
	17.88&28.92&33&41.52&42.12&45.6&48.4&51.84&51.96&54.12\\
	55.56&67.8&  68.64&68.64&68.88&84.12&93.12&98.64&105.12&105.84\\
	127.92&128.04&173.4 \\
	\hline
\end{tabular}
\end{table}

\begin{table}[h]
\scriptsize \centering  \caption{\label{table2} Descriptive Statistics for Revolutions before the failure time data. }

\begin{center}
	\begin{tabular}{cccccccccc}
		\hline \\
		Sample size$(n)$&Mean &Standard Deviation&Minimum Value &	Maximum Value&Skewness&Kurtosis \\
		\hline \\
		23 &72.2209& 37.491&17.88&173.4& 0.9413& 3.4863\\
		\hline
	\end{tabular}
\end{center}
\end{table}

\begin{table}[h]
\scriptsize \caption{\label{table14} Goodness-of-fit statistics for the competing models based on data set-2}
\begin{center}
	\begin{tabular}{p{1cm} cccccccc}
		\hline
		
		Models&MLEs& AIC& AICc& BIC& HQIC& {-$\ln \mathcal{L}$}
		&K-S & p-value\\
		\hline
		APTXL&$\hat{\alpha}$ = 46.4454  &230.9274&231.5274&233.1984&231.4986&113.4637
		&0.1290&0.8385 \\
		&$\hat{\beta}$ = 0.0460&&&&\\
		IXL&$\hat{\theta}$ = 7.6262 &396.4107&396.6011&397.5462&396.6962&197.2053
		&0.8890&3.3$e^{-16}$\\
		XL&$\hat{\beta}$ = 0.0270    &233.8752&234.0654&235.0104&234.1605&115.9375
		&0.5285&5.2$e^{-06}$\\
		L&$\hat{\theta}$ = 0.0273 &233.7563&235.6062&234.6062&233.7563&115.7354
		&0.1929&0.3593\\
		E&$\hat{\lambda}$ = 0.01385 &244.8675&247.0030&246.0030&245.1531&121.4338
		&0.3068&0.02634\\
		\hline
	\end{tabular}
\end{center}
\end{table}

Table \ref{table14}, summarizes the goodness-of-fit results for various competing models based on data set~2.
Among all the examined distributions, the APTXL model demonstrates the most satisfactory performance, producing the smallest values of AIC $(230.9274)$, AICc $(231.5274)$, BIC $(233.1984)$, HQIC $(231.4986)$, and negative log-likelihood $(113.4637)$.	Additionally, the K--S statistic $(0.1290)$ and its p-value $(0.8385)$ confirm that the APTXL distribution provides an excellent description of the data.

\begin{figure}[h]
\centering{
	\begin{tabular}{cc}
		\subfigure[]{\label{histo2} \includegraphics[height=2.0in, width = 2.3in]{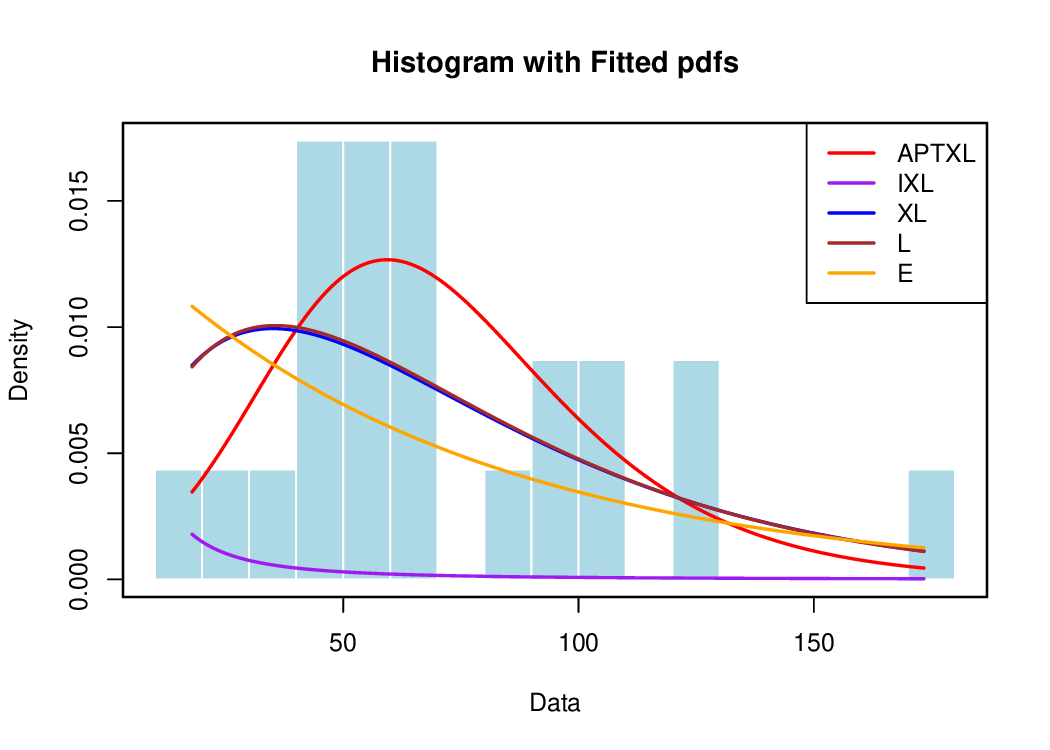}}
		\subfigure[]{\label{fittedcdf2} \includegraphics[height=2.0in, width = 2.3in]{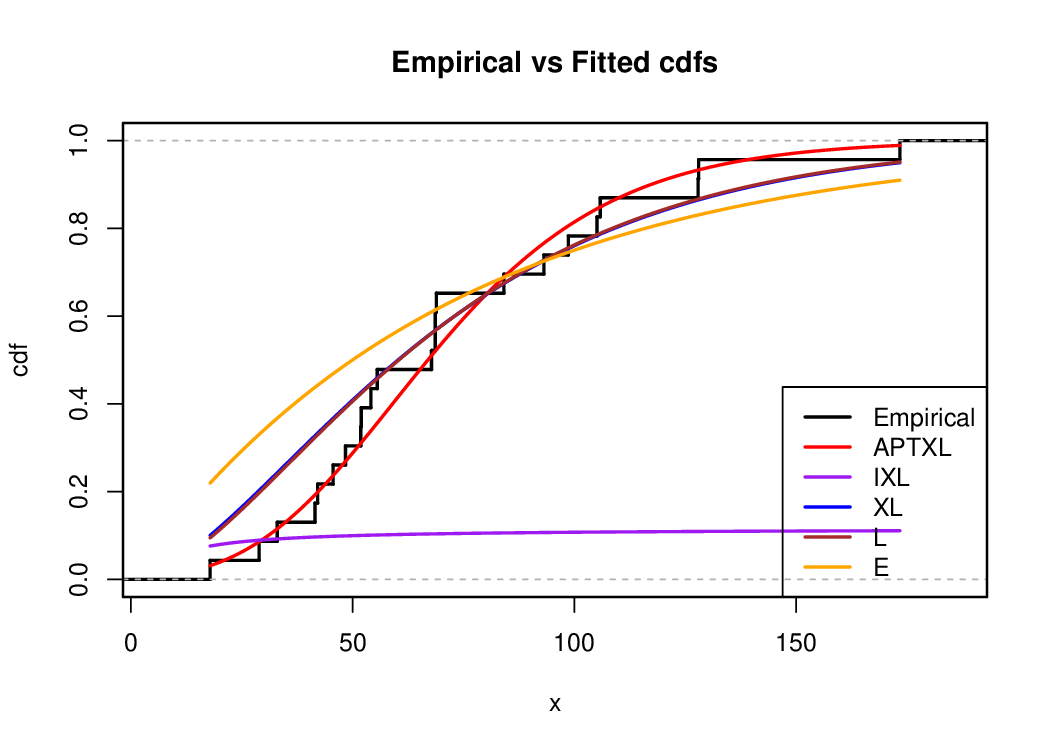}} \\
		\subfigure[]{\label{tt2} \includegraphics[height=2.5in, width = 2.3in]{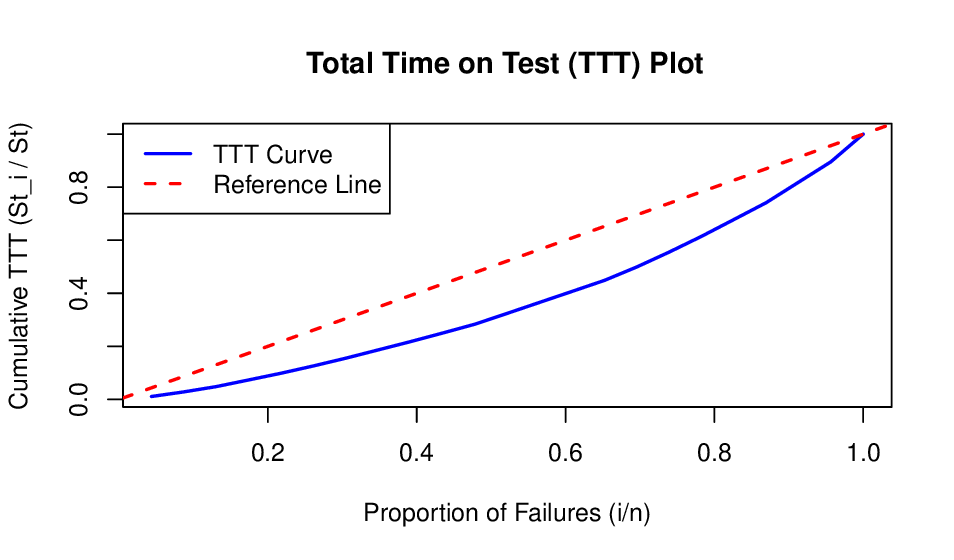}}
		\subfigure[]{\label{qq2}\includegraphics[height=2.5in, width = 2.3in]{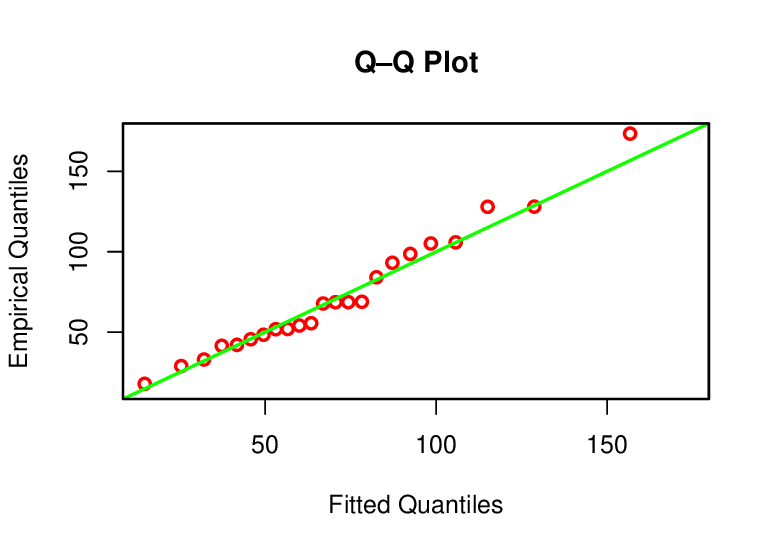}}
\end{tabular}}
\caption{$(a)$ represents the histogram and the $pdfs$ plot for the APTXL distribution fitted to the Revolutions before the failure time data;  $(b)$ the empirical and fitted $cdfs$ plot associated with the failure time data;  $(c)$ represents the scaled TTT plot for the Revolutions before the failure time data;  $(d)$  displays the Q-Q plot for the APTXL distribution related to the Revolutions before the failure time data.}
\end{figure}

The graphical analysis highlights the superior performance of the APTXL distribution in modeling the data set-2.
As shown in Fig. \ref{histo2}, the fitted APTXL $pdf$ closely follows the empirical histogram, accurately capturing the data's shape and peak.
Similarly, Fig. \ref{fittedcdf2} illustrates that the fitted $cdf$ aligns well with the empirical $cdf$, confirming an excellent overall fit. The TTT plot in Fig. \ref{tt2} and the Q-Q plots in Fig. \ref{qq2}, further support this conclusion, indicating that the APTXL model effectively represents the data set compared to other competing distributions.
\section{Conclusion and Future Scope}
This study provides a comprehensive investigation into the stochastic ordering and Bayesian estimation of the APTXL distribution. By deriving conditions for several stochastic orders namely the likelihood ratio, hazard rate, mean residual life, and usual stochastic order, the theoretical framework for reliability comparisons involving the APTXL-distributed lifetimes has been substantially expanded. The Bayesian estimation procedure, developed using both informative and non-informative priors, and implemented via MCMC simulation, offers robust parameter estimates under different loss functions. The simulation analysis demonstrates that the Bayesian estimators outperform classical maximum likelihood estimators in terms of bias and mean squared error, especially for small and moderate sample sizes. Applications to real-world reliability and biomedical data confirm that the APTXL distribution provides an excellent fit compared to competing lifetime models, highlighting its flexibility in modeling skewed or heavy-tailed data.

Future research may extend this work to regression frameworks incorporating covariates, multivariate and censored data settings, or to generalized families generated through transmutation or entropy-based transformations. Such extensions would further enhance the applicability of the APTXL distribution in practical reliability and survival analysis contexts.

\section*{Acknowledgment}

The first author is thankful to the Ministry of Human Resource Development (MHRD), India for the financial support.


\begin{thebibliography}{99}
	\bibitem{mahdavi2017new}
	Mahdavi, Abbas and Kundu, Debasis, A new method for generating distributions with an application to exponential distribution, Communications in Statistics-Theory and Methods, 46 (2017), 6543--6557.
	
	\bibitem{dey2019alpha}
	Dey, Sanku and Nassar, Mazen and Kumar, Devendra, Alpha power transformed inverse Lindley distribution: A distribution with an upside-down bathtub-shaped hazard function, Journal of Computational and Applied Mathematics, 348 (2019), 130--145. 
	\bibitem{dey2019alpha}
	Dey, Sanku and Ghosh, Indranil and Kumar, Devendra, Alpha power transformed inverse {L}indley distribution: A distribution with an upside-down bathtub-shaped hazard function, Dey, Sanku and Nassar, Mazen and Kumar, Devendra, 348 (2019), 130--145. 
	
	\bibitem{dey2019alpha1}
Dey, Sanku and Ghosh, Indranil and Kumar, Devendra, Alpha-Power transformed Lindley distribution: properties and associated inference with application to earthquake data, Annals of Data Science, 6(2019), 623--650.

\bibitem{nassar2017alpha}
Nassar, M and Alzaatreh, A and Mead, M and Abo-Kasem, O, Alpha power {W}eibull distribution: Properties and applications, Communications in Statistics-Theory and Methods, 46(2017), 10236--10252.

\bibitem{hassan2018alpha}
Hassan, Amal S and Mohamd, Rokaya E and Elgarhy, M and Fayomi, Aisha, Alpha power transformed extended exponential distribution: properties and applications, Journal of Nonlinear Sciences and Applications, 12(2018), 62--67. 

\bibitem{eissa2023alpha}
Eissa, Fatehi Yahya and Sonar, Chhaya Dhanraj, Alpha power transformed extended power {L}indley distribution, Journal of Statistical Theory and Applications, 22(2023), 1--18. 

\bibitem{nassar2019marshall}
Nassar, Mazen and Kumar, Devendra and Dey, Sanku and Cordeiro, Gauss M and Afify, Ahmed Z, The Marshall--Olkin alpha power family of distributions with applications, Journal of Computational and Applied Mathematics, 351(2019), 41--53. 

\bibitem{eltehiwy2020alpha}
Eltehiwy, Mahmoud, On the alpha power transformed power inverse {L}indley distribution, Journal of the Indian Society for Probability and Statistics, 21(2020), 201--224. 

\bibitem{aldahlan2020alpha}
Aldahlan, Maha A, Alpha Power Transformed Log-Logistic Distribution with Application to Breaking Stress Data, Advances in Mathematical Physics, 2020(2020), 2193787. 

\bibitem{okorie2021alpha}
Okorie, Idika E and Ohakwe, Johnson and Osu, Bright O and Onyemachi, Chris U, $\alpha$-Power transformed transformed power function distribution with applications, Heliyon, 7(2021).

\bibitem{amer2020alpha}
Amer, Yasser M, Alpha-{P}ower Transformed {L}omax Distribution: Properties and Application, 2020.

\bibitem{alsadat2024new}
Alsadat, Najwan, A new extension of {XL}indley distribution with mathematical properties, estimation, and application on the rainfall data, Heliyon, 10(2024).

\bibitem{chouia2021xlindley}
Chouia, Sarra and Zeghdoudi, Halim, The {XL}indley distribution: Properties and application, Journal of Statistical Theory and Applications, 20(2021), 318--327. 

\bibitem{shaked1994stochastic}
Shaked, Moshe and Shanthikumar, J George, Stochastic orders and their applications, Academic Press, New York, 1994. 

\bibitem{arnold1983bayesian}
Arnold, Barry C and Press, S James, Bayesian inference for {P}areto populations, Journal of Econometrics, 21(1983), 287--306. 

\bibitem{brooks1998markov}
Brooks, Stephen, Markov chain Monte Carlo method and its application, Journal of the royal statistical society: series D (the Statistician), 47(1998), 69--100.

\bibitem{feynman1987mr}
eynman, Richard P, Mr. {F}eynman goes to {W}ashington, ngineering and science, 51(1987), 6--22.

\bibitem{maiti2021estimation}
Maiti, Kousik and Kayal, Suchandan, Estimation of parameters and reliability characteristics for a generalized {R}ayleigh distribution under progressive type-{II} censored sample, Communications in Statistics-Simulation and Computation, 50(2021), 3669--3698. 

\bibitem{basu1991bayesian}
Basu, AP and Ebrahimi, Nader, Bayesian approach to life testing and reliability estimation using asymmetric loss function, Journal of statistical planning and inference, 29(1991), 21--31. 

\bibitem{parsian1992minimaxity}
Parsian, A and Sanjari Farsipour, N and Nematollahi, N, On the minimaxity of {P}itman type estimator under a {LINEX} loss function, Communications in Statistics-Theory and Methods, 22(1992), 97--113. 

\bibitem{basu1991bayesian}
Basu, AP and Ebrahimi, Nader, Bayesian approach to life testing and reliability estimation using asymmetric loss function, Journal of statistical planning and inference, 29(1991), 21--31. 

\bibitem{calabria1994bayes}
Calabria, R and Pulcini, G, Bayes 2-sample prediction for the inverse {W}eibull distribution, Communications in Statistics-Theory and Methods, 23(1994), 1811--1824. 

\bibitem{lawless2011statistical}
Lawless, Jerald F, Statistical models and methods for lifetime data, 2011.

\bibitem{lee2017bayesian}
Lee, Kyeongjun and Cho, Youngseuk, Bayesian and maximum likelihood estimations of the inverted exponentiated half logistic distribution under progressive {T}ype {II} censoring, Journal of Applied Statistics, 44(2017), 811--832. 

\bibitem{bjerkedal1960acquisition}
Bjerkedal, Tor, Acquisition of Resistance in Guinea Pies infected with Different Doses of Virulent Tubercle Bacilli, 1960.


\bibitem{maiti2023estimating}
Maiti, Kousik and Kayal, Suchandan, Estimating reliability characteristics of the log-logistic distribution under progressive censoring with two applications, Annals of Data Science, 10(2023), 89--128. 

\bibitem{varian1975bayesian}
Varian, Hal R, Studies in Bayesian econometrics and statistics in honor of Leonard J. Savage, 1975. 

 \bibitem{beghriche2023inverse}
Beghriche, Abdelfateh and Tashkandy, Yusra A and Bakr, Mahmoud E and Zeghdoudi, Halim and Gemeay, Ahmed M and Hossain, Md Moyazzem and Muse, Abdisalam Hassan, The inverse {XL}indley distribution: Properties and application, IEEE Access, 11(2023), 47272--47281. 

 \bibitem{ghitany2008lindley}
 Ghitany, Mohamed E and Atieh, Barbra and Nadarajah, Saralees, Lindley distribution and its application, Mathematics and computers in simulation, 78(2008), 493--506.
 
  \bibitem{balakrishnan1996exponential}
  Balakrishnan, N., Exponential Distribution: Theory, Methods and Applications, Routledge, 1996.
  
\end{thebibliography}
\end{document}